\documentclass[10pt]{article}
\usepackage[letterpaper,margin=0.85in,top=0.8in,bottom=0.8in]{geometry}
\usepackage[T1]{fontenc}
\usepackage{lmodern}
\usepackage{amsmath,amssymb,amsthm,booktabs,tabularx,array,graphicx,xcolor}
\usepackage{microtype,enumitem,fancyhdr,caption,placeins}
\usepackage[colorlinks=true,linkcolor=teal,citecolor=teal,urlcolor=teal]{hyperref}
\graphicspath{{figures/}}

\newtheorem{theorem}{Theorem}

\newtheorem{corollary}[theorem]{Corollary}
\theoremstyle{definition}

\newcommand{\HugeWord}{{
    \fontencoding{T1}\fontfamily{qtm}
    \fontseries{b}\fontshape{n}
    \fontsize{23}{27}\selectfont \textsc{Huge}}}

\newcommand{\HotWord}{{
    \fontencoding{T1}\fontfamily{qzc}
    \fontseries{m}\fontshape{it}
    \fontsize{23}{27}\selectfont  H{\fontsize{17}{18}\selectfont OT}}}

\newcommand{\TinyWord}{{
    \fontencoding{T1}\fontfamily{qcr}
    \fontseries{m}\fontshape{n}
    \fontsize{11}{14}\selectfont \textsc{Tiny}}}

\title{\HugeWord\ Squares,\hspace{-.55cm} \HotWord \hspace{.09cm} Tiles,\hspace{-.55cm} \TinyWord\ Logs:\\[3pt]
\large $N\times N$ Squares from $O(\log^* N)$ Tile Types\\
in the High-Temperature Two-Handed Assembly Model\thanks{This research was supported in part by National Science Foundation Grant CCF-2329918.}}
\author{Robert Schweller}
\date{robert.schweller@utrgv.edu\\University of Texas Rio Grande Valley}

\begin{document}
\maketitle

\begin{abstract}
We describe an $O(\log^* N)$ tile-complexity construction for exact
$N\times N$ squares in the two-handed assembly model, using nonnegative
glue strengths and a single temperature $\tau=16N$ that remains fixed
throughout assembly. This improves the previous $O(2^{\log^* N})$ upper
bound of Schweller, Winslow, and Wylie. Their construction uses two
recursively generated square sizes: one supplies the planks of a
high-temperature counter, and the other corrects its final height.
Our modification uses copies of one recursive child square in two
counting phases whose row heights differ by one. The phase lengths are
encoded in numerical glue strengths, and an explicit parameter choice
achieves every sufficiently large target size while respecting counter
capacity. Sharing the child tile set changes the recursive cost from
two smaller constructions per level to one, yielding the log-star bound.
The assembly guarantee is shape-based where every producible assembly has a
growth path to a terminal square of the prescribed size.  As a consequence, finite connected shapes $S$ of sufficiently large
Kolmogorov complexity $K_U(S)$ can be uniquely assembled at a suitable scale using $O(\log^* K_U(S))$ tile types, where $U$ is a fixed universal Turing machine. This paper provides an illustrated overview of the square construction and its consequence for scaled shapes. A companion full write-up and
Lean formalization provide the detailed development of the square result.
\end{abstract}

\section{Introduction}
One of the most fundamental and well-studied problems in tile self-assembly
is to build an $N\times N$ square using as few distinct tile types as
possible. Classic results establish an $O(\log N/\log\log N)$ upper bound
for every $N$ and a matching lower bound for almost all $N$ in the abstract
tile assembly model (aTAM) at constant temperature~\cite{RW00,ACGH01}.
The same asymptotic bounds hold in the two-handed assembly model (2HAM)
when temperature is bounded by a constant independent of
$N$~\cite{SWW19}. Here, the \emph{temperature} is the minimum total bonding
strength required for an attachment. The lower bound follows from a
counting argument: after glue labels are renamed canonically, a system
with $t$ tile types and constant temperature can be described using
$O(t\log t)$ bits, whereas most target side lengths require
$\Omega(\log N)$ bits to specify.

Allowing the temperature to depend on $N$ removes the numerical bound
used in this argument. A large temperature and correspondingly large
glue strengths might encode information about the target size without
requiring additional tile types. The temperature is still fixed throughout
each assembly process; it is not changed as assembly proceeds. In the
singleton-seeded aTAM, however, this freedom does not improve the
asymptotic bound for almost all $N$. Chen, Doty, and Seki~\cite{CDS15}
formalize the attachment behavior of a tile by its \emph{cooperation set}:
the subsets of its four sides whose combined strength permits attachment. The number of possible cooperation sets per tile type is bounded
by an absolute constant. Consequently,
even at unrestricted temperature, a $t$-type system has an equivalent
behavioral description of length $O(t\log t)$, and the counting lower
bound survives.

The 2HAM~\cite{Cannon13} allows any two producible assemblies to attach,
provided they do not overlap and the total strength of their matching
boundary glues is at least the system temperature. An attachment can
therefore involve an arbitrarily long interface. Unlike singleton
attachment, this permits the system to test a large numerical threshold
against many simultaneous contacts. Schweller, Winslow, and
Wylie~\cite{SWW19} exploit this mechanism to assemble every $N\times N$
square using $O(2^{\log^* N})$ tile types, with temperature and glue
strengths bounded by $O(N)$. Throughout this paper, logarithms have base
two, and $\log^* N$ is the number of iterated logarithms needed to reduce
$N$ to at most one.

A natural question is whether this tile complexity can be reduced
further; Schweller, Winslow, and Wylie pose the optimality question in
their concluding discussion~\cite{SWW19}. Their construction suggests a
specific route. To build a square of side $N$, they recursively build a
smaller square $X$ of side $x=O(\log N)$. Copies of $X$ initiate binary
counters that form long rectangular \emph{planks}. These planks have a
common length, exponential in $x$, and nondeterministically chosen
transition positions along their boundaries. A high-temperature unary
counter stacks them to obtain a height controlled by numerical glue
strengths. Since the stack grows in increments determined by the plank
height, a second recursively constructed square $Y$ supplies a residual
height correction. Finishing tiles extend the resulting scaffold to an
exact square. The two recursive tile sets give the upper-bound recurrence
\[
 T_{\mathrm{old}}(N)\le
 T_{\mathrm{old}}(x)+T_{\mathrm{old}}(y)+O(1),
 \qquad x,y=O(\log N),
\]
and hence $T_{\mathrm{old}}(N)=O(2^{\log^* N})$.

The improvement described here eliminates the second recursive size.
The same $x\times x$ child square supplies two successive counting phases
whose row heights differ by one. Adjusting the two phase lengths corrects
the height residue using only a constant number of additional tile types.
The recursive tile set is shared by both phases, giving
\[
 T_{\mathrm{new}}(N)\le T_{\mathrm{new}}(x)+O(1),
 \qquad x\le\lfloor\log_2 N\rfloor,
\]
and therefore $T_{\mathrm{new}}(N)=O(\log^* N)$. Section~\ref{sec:overview}
explains the original construction, the change to its height correction,
and the assembly properties needed to realize this recurrence.

\subsection{Main results}
We summarize the square bound and its consequence for general shapes.

\begin{theorem}[Exact squares]\label{thm:logstar-squares}
There is a constant $N_0$ such that, for every integer $N\ge N_0$,
there exists a singleton-start 2HAM system $(T_N,\tau_N)$ with
nonnegative integer glue strengths satisfying
\[
  |T_N|=O(\log^* N),
  \qquad \tau_N=16N,
\]
that uniquely assembles an exact $N\times N$ square. Specifically,
every producible assembly has a growth path to a terminal assembly
whose domain, up to translation, is $\{0,\ldots,N-1\}^2$.
The temperature remains fixed throughout assembly; different terminal
assemblies may have different internal tile assignments.
\end{theorem}

The construction preserves the exposed boundary format used in the
general-shape reduction of Schweller, Winslow, and Wylie~\cite[Section~3.2]{SWW19}.
Combining this reduction with Theorem~\ref{thm:logstar-squares} gives
the following corollary.

Fix a universal Turing machine $U$ and a binary encoding of finite lists
of lattice points. Let $K_U(S)$ be the minimum length of a binary program
that makes $U$ halt and output the points of $S$, up to translation.
For an integer $m\ge1$, define
\[
 S^{(m)}=
 \bigl\{(mx+i,my+j):(x,y)\in S,\;
                    i,j\in\{0,\ldots,m-1\}\bigr\}.
\]

\begin{corollary}[Scaled shapes]\label{cor:logstar-shapes}
Fix a universal Turing machine $U$. There is a constant $K_0$ such
that, for every finite, nonempty shape $S\subset\mathbb Z^2$ that
is connected by grid edges and satisfies $K_U(S)\ge K_0$, there
exist an integer scale factor $m\ge1$ and a singleton-start 2HAM
system $(T_S,\tau_S)$ with nonnegative integer glue strengths that
uniquely assembles $S^{(m)}$ and satisfies
\[
  |T_S|=O\!\left(\log^* K_U(S)\right).
\]
The implicit constant may depend on $U$ and the fixed output encoding,
but not on $S$. The scale factor and temperature may depend on $S$;
the temperature is fixed during assembly.
\end{corollary}

\begin{proof}[Proof sketch]
Choose $K_0\ge2$ sufficiently large that $2^{K_0}\ge N_0$, where
$N_0$ is the constant in Theorem~\ref{thm:logstar-squares}.
Let $p$ be a shortest program for $S$, and put $k=|p|=K_U(S)$.
Let $n$ be the integer whose binary representation is obtained
by prefixing a single $1$ bit to $p$.
Then $2^k\le n<2^{k+1}$ and $n\ge N_0$, so we may apply the
boundary-preserving square construction of
Theorem~\ref{thm:logstar-squares} at side length $n$.

The unary-to-binary conversion and shape-construction reduction
of~\cite[Section~3.2]{SWW19}, using the universal constructor
of~\cite{SW07}, recover $p$ from this square and assemble a suitably
scaled copy of $S$ using $O(1)$ additional tile types.
The additional tile types depend only on $U$ and the fixed output
encoding, not on $S$. The reduction incorporates the encoding and
computation assemblies into the scaled shape and preserves unique
shape assembly. Consequently, the total number of tile types is
\[
  O(\log^* n)
    =O(\log^* k)
    =O\!\left(\log^* K_U(S)\right).
\]
\end{proof}

\paragraph{Companion materials.}
The \href{https://github.com/asarg/AI-assisted-research/blob/main/papers/logStarSquares/logstar_2ham_full_writeup.pdf}{full write-up}~\cite{LogStarFullWriteup}
and \href{https://github.com/asarg/AI-assisted-research/blob/main/papers/logStarSquares/logstar_square_lean.zip}{Lean source archive}~\cite{LogStarLean}
are available alongside this overview in the
\href{https://github.com/asarg/AI-assisted-research/tree/main/papers/logStarSquares}{project repository}.\footnote{\url{https://github.com/asarg/AI-assisted-research/tree/main/papers/logStarSquares}}
The archive's README specifies the formal theorem, the pinned toolchain,
the build and audit commands, and the scope of the recorded checks. The formalized square upper bound of
Theorem~\ref{thm:logstar-squares} is an existence result for a finite tile system;
the productive restriction used in the proof is not an extracted
algorithm for computing the final tile set. The lower-bound discussion
in the full write-up is separate from this upper-bound formalization.

\subsection{Related work}\label{sec:related-work}
The classical square bounds of Rothemund and Winfree~\cite{RW00} and
Adleman et al.~\cite{ACGH01} place tile complexity in an information-theoretic
framework. Soloveichik and Winfree~\cite{SW07} extend this viewpoint to
general shapes, relating the number of tile types to a shape's Kolmogorov
complexity when scaling is permitted. These results highlight the
importance of specifying which resources can encode the target: tile
types, numerical glue strengths, scale, or external control of assembly.
Our square construction achieves exact dimensions, while
Corollary~\ref{cor:logstar-shapes} permits scaling for general shapes. Both results use nonnegative glues and encode information about the target partly in the temperature and glue strengths.

For hierarchical assembly, Cannon et al.~\cite{Cannon13} compare the
2HAM with the seeded aTAM. The high-temperature construction of
Schweller, Winslow, and Wylie~\cite{SWW19} is the direct predecessor of
the present work. Our modification retains its plank and unary-counter
strategy while sharing one recursive tile set across two row pitches.  Their general-shape reduction gives an
$O(2^{\log^* K_U(S)})$ tile-complexity bound when scaling is permitted. Applying that reduction to our square construction improves this bound to $O(\log^* K_U(S))$. Chalk et al.~\cite{CLSW18} obtain a constant tile-type bound for arbitrary
connected shapes at a suitable scale by tuning temperature and glue
strengths in a variant allowing a repulsive glue. The use of a repulsive glue distinguishes that model from our
scaled-shape corollary, which uses only nonnegative glue strengths. In the seeded aTAM, the strength-free
description of Chen, Doty, and Seki~\cite{CDS15} explains why unrestricted
temperature alone does not remove the usual counting lower bound.

Other models reduce tile complexity by providing external information
during assembly. Kao and Schweller~\cite{KS06} use a sequence of
temperature changes to program square dimensions into a constant-size
tile set. Demaine et al.~\cite{Demaine08} introduce staged self-assembly,
in which controlled mixing of intermediate assemblies carries information
about the target. The construction considered here uses one fixed
temperature and autonomous two-handed growth, without a prescribed
temperature schedule or staged mixing protocol. Its improvement comes
from reducing the number of distinct recursive tile sets within this
fixed model.

\section{Improving to \texorpdfstring{$O(\log^* N)$}{O(log* N)}}\label{sec:overview}
We use the singleton-start, nonnegative-glue 2HAM formulation
of~\cite{SWW19}: tiles are unit squares that may translate but not rotate,
and unlimited copies of each tile type are available. Unique assembly of
a shape means that \emph{every} producible assembly has a growth path to
an assembly of that shape. Thus, a successful construction must accommodate
all of its nondeterministic plank choices. Different completed squares
may have different internal tile assignments.

\subsection{The original \texorpdfstring{$O(2^{\log^* N})$}{O(2\string^(log* N))} construction}
\begin{figure}[!ht]
\centering
\includegraphics[width=\linewidth]{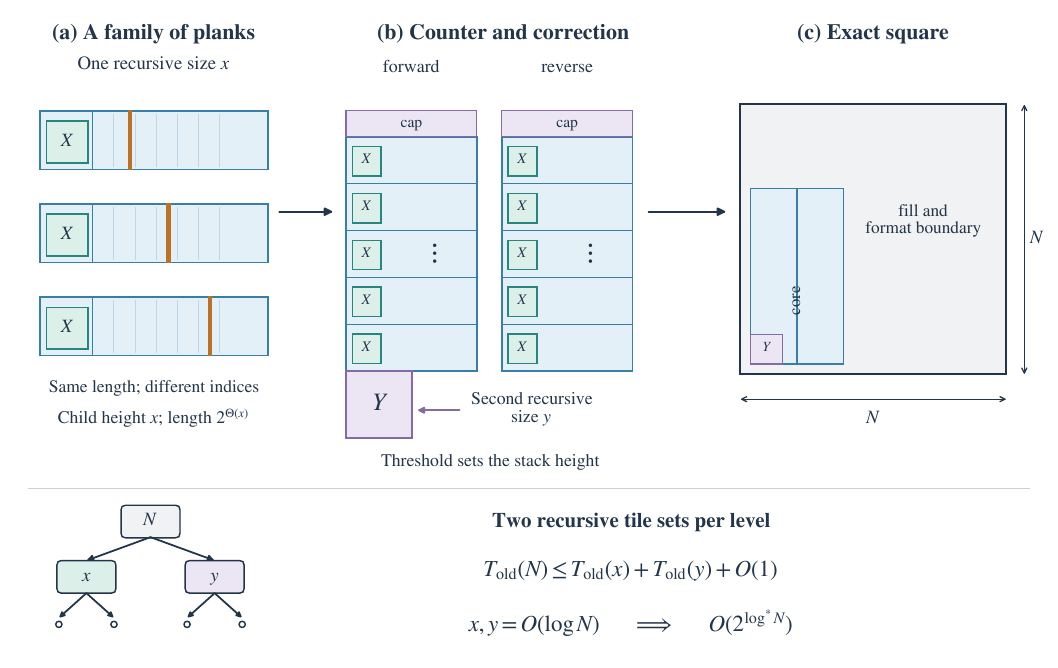}
\caption{Overview of the original construction of~\cite{SWW19}.
The repeated $X$ blocks share one recursive tile set; $Y$ supplies a
separately generated size correction. The recursion diagram records tile
set dependencies. This new schematic suppresses coatings, caps, and
boundary details; dimensions and row counts are not to scale.}
\label{fig:original}
\end{figure}

Figure~\ref{fig:original} summarizes the roles of the two recursive sizes
in~\cite[Sections~3.1 and~3.5--3.9]{SWW19}. A child square of side $x$
supports a counter with exponentially many columns. Its transition point
encodes an index along the plank boundary; the height remains $x$, up to
the constant padding used by the construction. Coatings translate these
indices into interfaces that permit the planks to stack in counter order.
Each successive attachment loses one unit of bonding strength, so the
chosen threshold determines where stacking stops.

A reverse counter accommodates indices unused by the forward counter.
The remaining height offset is supplied by the separately constructed
square $Y$. The finisher accounts for the scaffold's width as well as its
height when producing the exact $N\times N$ square. All nonrecursive
components use $O(1)$ tile types at a level. Thus the two smaller tile sets
yield the two-child recurrence in the introduction.

The resource being counted is the number of \emph{distinct tile types}.
Using many copies of an already available child square does not increase
that count. A second independently generated child size can increase it.
Accordingly, the target of the modification is the second recursive tile
set, even though many physical child squares and both counter directions
are still used.

\subsection{Eliminating the second recursion}
The key change is to switch to planks that are one unit taller partway
through the counter. Both phases use copies of the same recursive child
square; the extra height comes from a different coating. This lets the
counter correct its own height without a second recursive square.

\begin{figure}[!t]
\centering
\includegraphics[width=\linewidth]{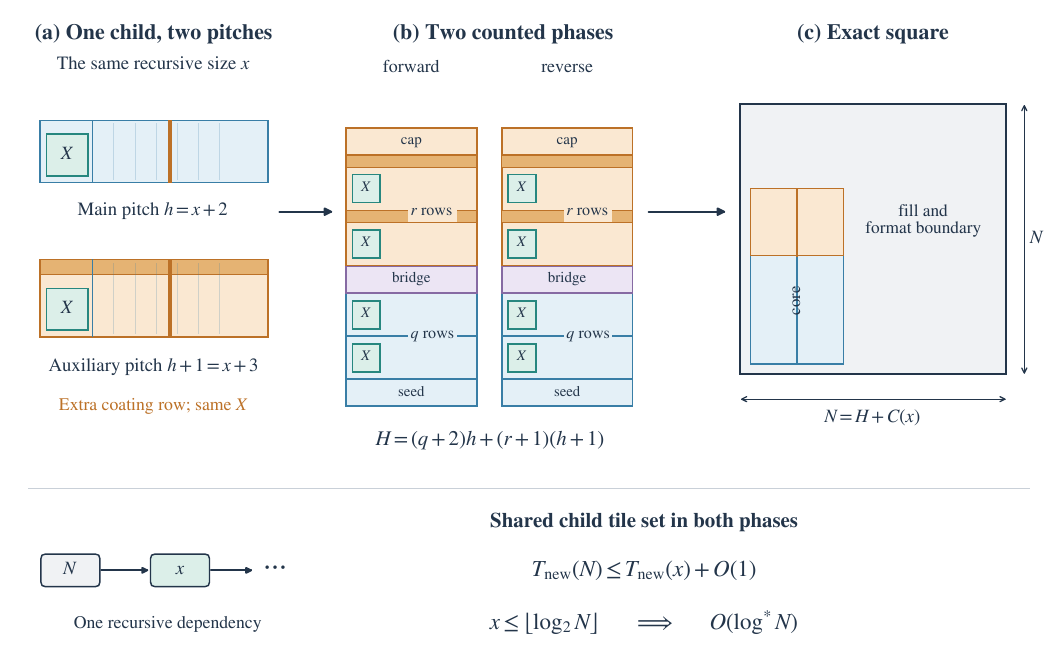}
\caption{One recursive child square supplies both phases. Blue rows
have pitch $h$; orange rows have pitch $h+1$. Each counter column has
a seed, $q$ main rows, a bridge, $r$ auxiliary rows, and a cap.
Moving the transition adjusts the height in unit steps. The drawing
is schematic, with repeated rows suppressed.}
\label{fig:modified}
\end{figure}

\paragraph{One child square, two row heights.}
Let $n$ be the target side at the current recursive level, with $n=N$
at the root. Recursively construct one square $X$ of side $x$. Its planks
initially form rows of pitch $h=x+2$, where pitch includes the plank
and its coating. A bridge then switches the counter to an auxiliary
phase whose coating adds one extra row of tiles, giving pitch $h+1$.
The child square and the tile set that produces it are unchanged.
Figure~\ref{fig:modified} illustrates this transition.

\paragraph{Choosing where to switch.}
Let $q$ and $r$ count the basic rows in the two phases. Including the
seed, bridge, and cap, the stack height is
\begin{equation}\label{eq:height}
 H=(q+2)h+(r+1)(h+1).
\end{equation}
For a fixed total number of basic rows, moving the transition one row
earlier replaces one row of height $h$ with one of height $h+1$.
The stack therefore becomes exactly one unit taller. Choosing the total
number of rows sets the coarse height, while choosing the transition
position provides the unit adjustment. The width and finishing apparatus
contribute an offset $C(x)$, so the target condition is $n=H+C(x)$.
The height correction is thus distributed among rows built from $X$.

The two phase lengths are encoded in numerical glue strengths. The main
phase grows until its prescribed endpoint, where a bridge changes the
phase labels and starts the taller rows. A final cap closes the auxiliary
phase at its prescribed endpoint. These coatings, bridge, and cap require
only a constant number of tile types. All phases and recursive levels
operate at the same fixed temperature $\tau=16N$.

The parameter choice must also respect the finite counter capacity.
The full write-up~\cite{LogStarFullWriteup} chooses
$x\le\lfloor\log_2 n\rfloor$ and feasible phase lengths for every
sufficiently large $n$; smaller targets use a constant-size base case.
As in the original construction, forward and reverse counters provide
destinations for all source-plank indices. The full proof also handles
partial assemblies, excludes unintended attachments, and establishes
that every producible assembly can complete to the required square.

\paragraph{Tile complexity.}
Both phases share the child tile set, which is counted only once.
The coatings, bridge, counters, and finisher contribute only $O(1)$
additional types per level. Hence
\[
 T_{\mathrm{new}}(n)\le T_{\mathrm{new}}(x)+O(1),
 \qquad x\le\lfloor\log_2 n\rfloor.
\]
There are $O(\log^* N)$ recursive levels, giving
$T_{\mathrm{new}}(N)=O(\log^* N)$. The finisher also preserves the
boundary interface needed by the square-to-shape reduction
of~\cite[Section~3.2]{SWW19}, yielding
Corollary~\ref{cor:logstar-shapes}.

\FloatBarrier
\section*{AI use statement}
The results presented in this paper were obtained through a collaborative,
iterative back-and-forth between the authors and GPT-6 Astra. The
model contributed to the development and refinement of the construction and proof arguments through this exchange, and assisted with the written exposition. The human authors directed the research and are responsible for the mathematical claims and final presentation. The companion full write-up and Lean development are provided to make the arguments and formal statements available for inspection. The scope and recorded status of the formal checks are documented in the Lean archive's
README~\cite{LogStarLean}.

\bibliographystyle{plain}
\bibliography{references}
\end{document}